\documentclass[acmtog,nonacm]{acmart}
\AtBeginDocument{%
  }

\setcopyright{none}
\acmISBN{978-1-4503-XXXX-X/2018/06}

\usepackage[ruled,vlined]{algorithm2e}
\usepackage{makecell}

\definecolor{accent}{RGB}{20, 80, 140}
\definecolor{subaccent}{RGB}{80, 90, 105}
\definecolor{rowgray}{RGB}{245, 247, 250}

\begin{document}
\setlength{\emergencystretch}{1.5em}

\title{Constellations of Clusters: Coupling Random Walks for Multi-Query Monte Carlo PDE Solvers}

\author{Yunfeng Liao}

\author{Xiucheng Li}
\affiliation{\institution{Harbin Institute of Technology (Shenzhen)}\city{Shenzhen}\state{Guangdong}\country{China}}









\begin{abstract}
Grid-free Monte Carlo PDE solvers typically sample random walks independently across queries, leaving considerable freedom in designing their joint distribution. We exploit this freedom to reduce both computational cost and estimation variance through a \textit{constellation of clusters}. Within each cluster, maximal coupling enables multiple walks to share continuations. Across clusters, connections are either established through pilot-selected common random numbers or formed dynamically through repeated coupling of active walks. The resulting correlations guide both sample allocation and gradient-domain reconstruction. Our framework extends to spatially varying coefficients, heat equations, branching, stochastic resetting, and source terms. Experiments demonstrate the efficiency of coupling across diverse geometries and PDEs.

\end{abstract}



\keywords{}


\maketitle
\thispagestyle{fancy}\fancyfoot[C]
{\footnotesize Preprint}

\section{Introduction}

\label{sec:introduction}

Grid-free solvers such as Walk on Spheres (WoS)~\cite{Muller1956} and Walk on Stars (WoSt)~\cite{Sawhney2023} solve PDEs via independent random-walk sampling, which naturally lends itself to parallelization across query points. However, such independence also leaves the spatial coherence among walks originating from distinct query points largely unexploited. Query points in close proximity often exhibit similar statistical behavior governed by the domain geometry and boundary conditions. Reusing samples across such queries can therefore improve sampling efficiency at little additional cost. For instance, \cite{Czekanski2026} lets a walk contribute to neighboring queries by reweighting with accordance to the analytic transition probability within a sphere; walk on probe (WoP)~\cite{Huang2026}~instead fits the solution field locally whose data comes from walks passing by. Similarly, \cite{Li2023NeuralCaches,Nam2024NeuralWoS}~leverages neural networks on the entire domain as the cache carrier rather than spherical harmonics (SH) on local spheres.

Spatial coherence offers another opportunity for variance reduction through correlations between walk returns. Concretely, a larger covariance $\text{Cov}(X,Y)$ implies a smaller variance of $X-Y$ as $\mathrm{Var}\left[X-Y\right]=\mathrm{Var}\left[X\right]+\mathrm{Var}\left[Y\right]-2\text{Cov}(X,Y)$. A key insight of gradient-domain (GD) reconstruction is that $\mathbb E[X]$ can also be estimated through $\mathbb E[Y]+\mathbb E[X-Y]$, which is particularly useful when $X-Y$ has substantially lower variance than either individual estimator.\cite{Wu2026}~leverages such extra difference estimators by constructing difference pairs with nearby query points and reweights the samples according to the empirical covariance by a least-square problem. A common approach is through common random numbers (CRN), which in WoS is implemented by endowing the same random walking direction on different spheres until one hits the boundary. Thereby, it is believed that the return of two variables is similar in analogous surroundings, which is exatly zero when two walks begin from the same place. Beyond CRN, there lies another coupling technique for Markov processes, \textit{maximal coupling}, which allows more than one paths to merge into one and thus saves the subsequent walking cost. For Monte Carlo methods, the major computation expenditure originates in geometry queries to work out the largest admissible scope of the next step. A successful coupling eliminates an entire continuation, allowing the saved computational budget to be allocated to additional samples.

Therefore, we introduce a method for coupling random walks across multiple PDE queries by designing their joint transition law. Our method operates online and preserves the marginal transition law of each walk, avoiding the truncation bias associated with finite-order SH approximations in WoP. For a group of nearby queries contained in a common ball, termed a \textit{cluster}, the overlap of their exit distributions determines the maximal probability that all walks exit at the same location. A draw from this common part gives the walks an identical continuation state. Every subsequent geometry query then serves the entire group, and the shared suffix cancels exactly from pairwise differences of boundary returns. Even spatially distant clusters may exhibit similar responses to shared random inputs, suggesting the possibility of long-range connections through CRN.

Together, these clusters and their connections form a \textit{constellation of clusters}.

Within each cluster, our sampler maximizes the probability of a common exit and recovers partial matches when a full match fails. Across clusters, connections can be selected in advance through pilot samples and realized via CRN, or emerge spontaneously when active walks enter a common ball and become eligible for further coupling. A scheduler exploits the latter opportunities through repeated coupling throughout the simulation. Finally, the covariance of the resulting joint returns, estimated from a small pilot budget, guides both sample allocation and GD reconstruction.

\begin{itemize}
\item An exit sampler based on maximal coupling with various extensions including heat equations, branching, resetting and PDEs with source terms.

\item Cross-cluster coupling through pilot-selected CRN pairs and a scheduler that repeatedly samples joint transitions for compatible active walks, letting those that reach the same state share a continuation.

\item A covariance-based pipeline combining gradient-domain reconstruction with prior sample allocation via pilot samples.

\end{itemize}

\section{Related Work}

\label{sec:related-work} \textbf{Path Reuse across PDE Queries}. WoS and its variants sample random walk exits from successive interior balls to solve elliptic problems~\cite{Muller1956,SawhneyCrane2020, Sawhney2023}. Many recent works focus on amortizing the cost of these walks by reusing the structure of the overall walks over a region: Boundary value caching stores estimates on the physical boundary~\cite{Miller2023} while the volumetric-version caches can be based on SHs in WoP~\cite{Huang2026} and neural networks~\cite{Li2023NeuralCaches,Nam2024NeuralWoS}; \cite{Jambon2026}~estimates local transition operators and solves for values at subdomain interfaces; \cite{Liao2026}~explicitly restores a compressed skeleton online of the scene to accelerate additional sampling. \cite{Czekanski2026}~is the most closest to our work, who uses the first exit of a walk to reweight its terminal value for nearby starts. Our method is purely online started by little pilot samples, allows paths to merge when active, and remains unbiased in each transition step compared with cache-based methods.

\textbf{Maximal Coupling.} Maximal coupling uses the common part of several distributions to maximize the probability that all draws agree~\cite{Thorisson2000}. \cite{LawlerVermesi2012}~couples the spherical exits of two Brownian motions and use a common continuation after a match. Recently, \cite{Zhou2026}~reuse one spatial walk across multiple target times at a fixed query location for heat equations. Our sampler applies this construction to groups of PDE walks and couples the residual exit laws so that subsets can still share a continuation when the full group fails to match, further extending to more random processes, which further allows Brownian particles in a temporal-spatial cylinder to couple beyond theirs.

\textbf{Reconstruction and Sample Allocation}. GD path tracing couples light paths to estimate differences between pixels and reconstructs the image from gradients and intensities~\cite{Kettunen2015}. \cite{Wu2026}~ develops a direct estimator of differences between PDE queries and combine them with point values. The proposed algorithm takes GD methods as postprocess since coupling significantly reduces the variance of within-cluster difference. Multilevel best linear unbiased estimation uses covariance to allocate a sampling budget across groups of jointly sampled models~\cite{SchadenUllmann2020,Croci2023}, which is adopted since there are various objects to allocate computation budget including single query points, clusters and their inter-connections.

\section{Method}

\label{sec:method}

\subsection{Maximal Coupling of Walk Exits}

Let $-\Delta u=f$ in a bounded domain $\Omega \subset \mathbb{R}^d$ with Dirichlet boundary data $g$. Consider a group of different query points $\mathcal{C}=\{x_{1},\dots,x_s\}$ contained in a common ball $B=B(c,R)\subset\Omega$. With the Dirichlet Green function for $-\Delta$ and the Poisson kernel $P_B(x_i,y)=-\partial_{n_y}G_B(x_i,y)$, the Green's representation gives 

\begin{equation}
u(x_i)=\int_{\partial B}^{}P_B(x_i,y)u(y)dS_y+ \int_{B}^{}G_B(x_i,z)f(z)dz
\end{equation}

We first consider the harmonic case that $f=0$. Each query sample requires an exit $Z_i$ beginning at $x_i$ drawn from $P_B(x_i,\cdot )$ and a continuation from $Z_i$ to estimate $u(Z_i)$. Whenever several walks share the same exit, a single continuation suffices for all of them.

Beyond computational savings, sharing continuations also benefits GD reconstruction~\cite{Kettunen2015,Wu2026}, where pointwise estimates are combined with estimates of their differences. In particular, matched walks yield identical returns, eliminating their contribution to the second moment of the difference estimator. We therefore seek a joint distribution of $Z_1,\dots,Z_s$ that maximizes their probability of agreement while preserving each marginal exit law.

For two queries, the density assigned to a common exit cannot exceed either marginal density. Therefore, the largest achievable probability of agreement is 

$
\mathbb{P}\left\{Z_{1}=Z_{2}\right\}=\int_{\partial B}^{} \min\{p_{1}(y),p_{2}(y)\}dS_y = 1- \frac{1}{2} \int_{\partial B}|p_{1}(y)-p_{2}(y)|=1-\text{TV}(p_{1},p_{2}),
$

 which can be easily generaized to a cluster of $s$ queries where the common density and its mass are $h(y)=\min_{1\leq i\leq s}p_i(y),m= \int_{\partial B}^{}h(y)dS_y$. Each marginal then admits the mixture decomposition 

\begin{equation}
p_i(y)=mq(y)+(1-m)r_i(y)
\end{equation}

 in which $q(y)=\frac{h(y)}{m},r_i(y)= \frac{p_i(y)-h(y)}{1-m}$ are the corresponding normalized probability density.

\begin{figure}[t]
\centering
\includegraphics[width=\linewidth]{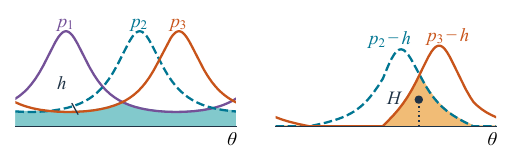}
\caption{Three disk exit densities as functions of angle. The teal area gives the probability of a common exit. If walk 1 keeps a rejected proposal, the residuals of walks 2 and 3 still overlap (orange). A trial with height $H$ below both curves assigns them the same exit.}
\Description{The pointwise minimum of three densities and the remaining overlap of two residual subdensities.}
\label{fig:exit-overlap}
\end{figure}

With probability $m$, all walks share a common exit drawn from $q$, achieving the maximum probability of agreement~\cite{Thorisson2000}. Otherwise, each walk must draw from its residual density $r_i$. For two walks, subtracting the pointwise minimum leaves at most one positive residual density at each exit location, indicating no more possible couplings. But for larger clusters, several residual densities may remain positive at the same location, allowing subsets of walks to share a continuation even when the entire cluster fails to couple (Fig.~\ref{fig:exit-overlap}).

Algorithm~\ref{alg:coupled_wos} maintains a set $J$ of walks without an assigned exit. At each iteration, we uniformly select a walk $j\in J$ and draw a proposal $z\sim p_j$. On the first iteration, we accept $z$ for the entire cluster with probability $h(z)/p_j(z)$. Upon rejection, only walk $j$ retains the proposal, which already follows its residual distribution $r_j$. Subsequent iterations jointly sample the remaining residual distributions through shared rejection sampling. For walks that exit at distinct locations, we can still reduce the variance of their differences by inducing positive correlation between their continuations. Concretely, we employ CRN~\cite{GlassermanYao1992}, advancing these walks with the same sequence of random directions while allowing each to determine its own step radii and termination time, which produce similar boundary evaluations even when the walks fail to merge.

\begin{algorithm}[htbp]
\SetAlgoLined
\DontPrintSemicolon
\SetKwInOut{Input}{Input}
\SetKwInOut{Output}{Output}
\SetKw{Return}{return}
\Input{Safe ball $B$, starts $\mathcal C=\{x_i\}_{i=1}^s$, source $f$}
\Output{Returns $(Y_i)_{i=1}^s$}

$p_i\leftarrow P_B(x_i,\cdot),\quad h\leftarrow\min_i p_i,\quad J\leftarrow\{1,\ldots,s\}$\;
\While{$J\neq\emptyset$}{
    Sample $j\sim\mathrm{Uniform}(J),\ z\sim p_j,\ U\sim\mathcal U(0,1)$\;
    \eIf{$|J|=s$}{
        $I\leftarrow J$ \textbf{if} $Up_j(z)\leq h(z)$, \textbf{else} $\{j\}$\;
    }{
        $H\leftarrow U\sum_{k\in J}p_k(z)$\;
        $I\leftarrow\{i\in J:H<p_i(z)-h(z)\}$\;
    }
    $Z_i\leftarrow z\ (\forall i\in I),\quad J\leftarrow J\setminus I$\;
}
$A_i\leftarrow\mathrm{ConditionalSource}(B,x_i,Z_i,f)\quad(\forall i)$\;
$\mathcal Z\leftarrow\{Z_i:i=1,\ldots,s\}$\;
$(Q_z)_{z\in\mathcal Z}\leftarrow\mathrm{CRNWoS}(\mathcal Z)$\;
\Return{$(A_i+Q_{Z_i})_{i=1}^s$}\;
\caption{Multiway Maximal Coupled WoS}
\label{alg:coupled_wos}
\end{algorithm}

To verify the residual sampler, write $S_J(z)=\sum_{k\in J}p_k(z)$. In each trial, the joint density of proposing $z$ and accepting member $i\in J$ is $\frac{S_J(z)}{|J|} \frac{p_i(z)-h(z)}{S_J(z)} = \frac{p_i(z)-h(z)}{|J|}.$ Normalizing gives the desired residual density $r_i$, independently of the current pending set $J$. Throughout this procedure, $h$ remains the minimum over the original cluster.

\subsubsection{The Trade-off between Cluster Scales and Coupling Success Rate. }

Coupling more queries allows a single continuation to serve more queries simultaneously. However, enlarging a cluster can reduce the common mass $m$ and consequently impair the correlation between nearby queries. For $f=0$, matched walks yield identical returns. Denoting the failure of the full-cluster coupling by $F$, we have $\mathbb E[(Y_i-Y_j)^2]=(1-m)\mathbb E[(Y_i-Y_j)^2\mid F]$. Although our residual sampler recovers partial matches, it cannot always preserve the correlation obtained by coupling a pair alone as the following proposition reveals.

\begin{proposition}[Variance reappearance]
\label{prop:variance-reappearance}
For any $L>0$, there exist three queries in a common ball and bounded Dirichlet data such that adding the third query increases the difference variance of the first two by a factor greater than $L$ under Algorithm~\ref{alg:coupled_wos}.

\end{proposition}

This raises a natural question. How large can a cluster grow while retaining low-variance differences? The Poisson kernel provides a bound in terms of the spatial extent of the cluster.

\begin{proposition}[Variance bound for compact clusters]
\label{prop:compact-cluster}
Let $\mathcal C\subset B(c,\rho R)$ with $0\leq\rho<1$ be a cluster coupled on $B(c,R)\subset\mathbb R^d$. For any pair $i,j\in\mathcal C$, the harmonic returns satisfy

\begin{equation}
\operatorname{Var}(Y_i-Y_j) \leq 4\left[ \left(\frac{1+\rho}{1-\rho}\right)^d-1 \right]\min\{\operatorname{Var}(Y_i),\operatorname{Var}(Y_j)\}. \label{eq:compact-cluster-bound}
\end{equation}

\end{proposition}

Proposition~\ref{prop:compact-cluster} shows that the bound is independent of the cluster cardinality $s$. For fixed dimension $d$, it vanishes as $\rho\to0$, motivating the construction of spatially compact clusters that accommodate as many queries as possible within a prescribed fraction of the coupling radius.

\subsubsection{Source contributions conditional on a shared exit}

For $f\neq0$, walks reaching the same exit may have accumulated different source contributions inside $B$. Instead of estimating the non-harmonic part with extra paths like~\cite{Huang2026}, We estimate these contributions individually before merging their continuations.

Let $X_t$ be Brownian motion with generator $\Delta$, and let $\tau_B$ denote its first exit time from $B$. Conditioning on an exit $Z_i=y$ gives the Doob $h$-transform with harmonic function $P_B(\cdot,y)$. The conditional occupation density is $K_B(x_i,z\mid y) = G_B(x_i,z) \frac{P_B(z,y)}{P_B(x_i,y)}.$ Given a proposal density $d_i(\cdot\mid y)$ covering the integrand, a single interior sample yields the importance-sampling estimator

\begin{equation}
\label{eq:source-estimator}
W_i\sim d_i(\cdot\mid y), \qquad \widehat A_i= \frac{K_B(x_i,W_i\mid y)} {d_i(W_i\mid y)}f(W_i).
\end{equation}

Averaging over the marginal exit distribution recovers the original Green integral:

\begin{equation}
\begin{aligned}
\mathbb E[\widehat A_i] &= \int_{\partial B}p_i(y) \mathbb{E}\left[\int_{0}^{\tau_B}f(X_t)dt\bigg|Z_i=y\right]
 \\&=\int_{\partial B}p_i(y) 
\int_B K_B(x_i,z\mid y)f(z)\,dz\,dS_y\\
&=\int_B G_B(x_i,z)f(z)\,dz.
\end{aligned}
\end{equation}

For two matched walks $i,j$, the resulting estimators satisfy $Y_\alpha=\hat{A}_\alpha+Q_\alpha,\alpha \in \{i,j\}$, whose difference $Y_i-Y_j=\hat{A}_i-\hat{A}_j$. The shared continuation still cancels exactly. Each incoming walk requires only one additional interior source evaluation before merging.

\textit{Conditional source sampling in 2D and 3D.} Let $a=(x_i-c)/R$ and $\zeta=(y-c)/R$. We map the start to the origin using the inverse of the unit-ball automorphism $F_a(w)=a+\lambda_a(w)(w+\|w\|^2a)$, where $\lambda_a(w)=(1-\|a\|^2)/(1+2a\cdot w+\|a\|^2\|w\|^2)$ is its local scale factor. The transformed exit is $\xi=F_{-a}(\zeta)$. Since the Poisson factor has unit angular average, the radial density remains proportional to $\rho^{d-1}G_{\mathbb B}(0,\rho)$. With independent $U_i\sim\mathcal U(0,1)$, we sample it directly by $\sqrt{U_{1}U_{2}}\sim -4 \rho \log \rho$ and $\operatorname{median}(U_1,U_2,U_3)\sim 6\rho(1-\rho)$ in $\mathbb{R}^2$ and $\mathbb{R}^3$, respectively. Then draw $\omega$ from the unit-ball Poisson kernel at $\rho\xi$ and set $w=\rho\omega$. Mapping back scales the conditional occupation kernel by $(R\lambda_a(w))^{2-d}$ and the volume element by $(R\lambda_a(w))^d$. Together with the centered Green mass $1/(2d)$, this yields the estimator $\widehat A_i=R^2\lambda_a(w)^2 f(c+RF_a(w))/(2d)$.

\subsection{Coupling Beyond Harmonic Measures}

The preceding construction relies on a simple observation. Once two walks reach states with identical conditional future laws, a single continuation suffices for both. While Walk on Probes reuses samples on fixed spheres~\cite{Huang2026}, our coupling framework also accommodates interior events, common time slices, and stochastic jumps.

\textbf{Coupling on Spheres: Spatially varying coefficients.} Consider $-\nabla\cdot(\alpha\nabla u)+\sigma u=f$ with smooth $\alpha>0$ and $\sigma\ge0$. Following~\cite{Sawhney2022}, set $a=\sqrt\alpha$ and $v=au$. Substitution gives $(-\Delta+V)v=f/a$ with $V=\sigma/\alpha+\Delta a/a$. For a constant $\kappa>0$, write $(-\Delta+\kappa)v=f/a+(\kappa-V)v$. The Green and Poisson kernels of $-\Delta+\kappa$ give a single transition law on $B\cup\partial B$, $p_i(z)=\kappa G_{B,\kappa}(x_i,z)\mathbf{1}_{z \in B}+P_{B,\kappa}(x_i,z)\mathbf{1}_{z \in \partial B}$ relative to volume and surface area, respectively. These are the two outcomes of a race between a rate-$\kappa$ clock and the ball exit. We maximally couple the mixed transition densities $p_i$ and estimate the source contribution $f/a$ as in Eq.~\eqref{eq:source-estimator}, using the screened Green function and the mixed transition kernel. Matched walks share a continuation with weight one on the sphere and $1-V(z)/\kappa$ in the interior. Dividing each return by $a(x_i)$ recovers the original solution. Specifically, setting $\alpha=1,\sigma=0,\kappa=0$ recovers the ordinary exit and source sampler.

\textbf{Coupling on Space-time Cylinders: Time-dependent diffusion.} \cite{Zhou2026} walks on space-time cylinders $C(x_i,r,t_{0},t)=B(x_i,r)\times[t_{0}, t]$ to reuse a single spatial walk across multiple target times at a fixed location. By time homogeneity, cylinders $C(x_i,r,t-kT-T,t-kT)$ induce identical exit laws up to a temporal translation, allowing queries at the same point but different time to couple together. We further extend this idea to distinct spatial and temporal starts by aligning the cylinder caps at a common time $t_*$ and maximally coupling the resulting spatial distributions.

For walks reaching the cap, let $\Delta_i=t_i-t_*$ denote the diffusion duration and $k_r(t,s)$ the killed heat kernel at distance $s$ from the center of a disk of radius $r$. The cap position is obtained by inverse transform sampling: $z_i=x_i+F_i^{-1}(U)\omega$, where $F_i(\rho)= {\int_0^\rho s\,k_r(\Delta_i,s)\,ds} / {\int_0^r s\,k_r(\Delta_i,s)\,ds},U\sim\mathcal U(0,1)$ and $\omega$ is an independent uniform unit direction. To implement $F_i^{-1}$, we precompute the radial CDF on the unit disk using the Bessel expansion of the heat kernel, interpolate it at $\Delta_i/r^2$, and invert it by binary search. Applying maximal coupling to these spatial distributions allows matched walks to continue from a common state $(z,t_*)$.

\textbf{Coupling Family Trees: Branching Brownian Motion}. Consider the semilinear equation $\Delta u+\beta(u^2-u)=0$ with Dirichlet data $g$, whose branching representation multiplies the boundary payoffs of all leaves generated by particles splitting into two at rate $\beta$. One can sample a shared splitting clock $E\sim\operatorname{Exp}(\beta)$ and apply the preceding space-time coupling with duration $\min(E,h_t)$ with diffusion step limit $h_t$. A successful match allows multiple particles to share an entire descendant tree.

Multiplicative returns impose an additional constraint. At a splitting position $z$, the two descendant estimators must satisfy $\mathbb E[Q_z^{(1)}Q_z^{(2)}\mid z] =\mathbb E[Q_z^{(1)}\mid z]\, \mathbb E[Q_z^{(2)}\mid z] =u(z)^2.$ We therefore assign a unique family-tree ID to each root sample. Children inherit their parent's IDs, while merged particles retain the union of their IDs. Only particles with disjoint family-tree ID sets are eligible for coupling. Whereas query-ID exclusion protects the effective sample size, family-tree exclusion preserves unbiasedness by maintaining independence between sibling subtrees.

\textbf{Coupling Globally: Stochastic Resetting}. At rate $\lambda$, a Brownian particle jumps to a new position drawn from a prescribed distribution $\mu$. A jump outside $\Omega$ terminates the walk with payoff $g$. Extending $u$ by $g$ outside $\Omega$, the corresponding stationary equation reads $\Delta u(x)+\lambda\left( \int u(z)\,d\mu(z)-u(x) \right)=0.$ Since the reset distribution is independent of the incoming state, all walks reaching their first reset admit a maximal coupling with unit agreement probability, regardless of their spatial separation or reset times. We therefore sample a single landing $Z\sim\mu$ per round and reuse its continuation for all such walks. Subsequent resets along the shared continuation draw fresh independent positions.

\subsection{Construct Inter-Cluster Connections}

\label{sec:cross-cluster}

The preceding analysis favors compact clusters, since including distant queries may deteriorate the coupling of nearby members. However, restricting all interactions to these clusters overlooks two opportunities of difference coherence for GD reuse. Spatially distant queries may exhibit highly correlated responses to shared random inputs, and walks originating from different clusters may become spatially close as they evolve. We exploit both observations to establish cross-cluster connections without enlarging the initial clusters. Together, the clusters and their connections form a \textbf{constellation}.

\subsubsection{Planned connections from shared inputs}

\label{sec:crn-motivation}

Let $T_i(\xi)$ denote the return of a walk starting at $x_i$ driven by a random stream $\xi$. For WoS, two walks share the same sequence of directions while independently determining their step radii and termination times. Denoting their standard deviations by $\sigma_i$ and $\sigma_j$ and their correlation by $r_{ij}$, we have $\operatorname{Var}(T_i-T_j) =(\sigma_i-\sigma_j)^2+2\sigma_i\sigma_j(1-r_{ij}).$ Thus, even spatially distant queries can provide low-variance differences for GD reconstruction when their returns are strongly correlated and have comparable variances.

Then the core challenge is how to discover these connections cheaply. We use pilot samples taking up a small budget portion to discover these potential long-range correlations. Naively, with $n$ clusters, it may require $m$ pilot samples for every possible cluster pair, where the total pilot amount is up to $\mathcal{O}(m\binom{n}{2})=\mathcal{O}(mn^2)$. By using $M$ independent pilot streams $\xi_1,\ldots,\xi_M$, each shared across all $N$ queries, one can yield a response matrix $T\in\mathbb R^{m\times n}$ with $T_{ki}=T_i(\xi_k)$. Centering and normalizing each nonconstant column to unit length gives $\widetilde T$, from which all pairwise correlations are estimated by $\widehat R=\widetilde T^\top\widetilde T$. This allows us to explore quadratically many potential connections using only $\mathcal{O}(mn)$ pilot walks. Criteria of estabilishing a long-range connection are quite open since emperical correlation and even unsupervised learning based on return distribution at a point all appear admissible.

We select pairs separated by at least $d_{\min}$ whose empirical correlation exceeds a threshold $r_0$ and confirm their correlation using extra independent pilot samples. For large query sets, we restrict the search to promising regions and use random-projection sketches to identify similar responses before evaluating their correlations explicitly.

Each retained pair constitutes a \emph{long edge} connecting two clusters. Sampling such an edge produces a pair of returns driven by a fresh shared random stream. Together with individual queries and local clusters, these edges compete for the sampling budget according to their covariance and computational cost.

\subsubsection{Connections Formed in Flight}

While planned connections exploit correlations predicted at the initial queries, additional connections can spontaneously emerge during the walks themselves. For instance, two initially distant walks may enter a common safe ball after several transitions, making them eligible for the same maximal coupling used within a cluster.

\begin{figure}[t]
\centering
\includegraphics[width=\linewidth]{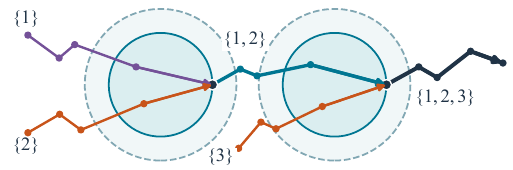}
\caption{Two successive matches. Dashed circles mark meeting regions and solid circles mark coupling disks. Walks 1 and 2 draw the same exit on the first disk. Their shared continuation then couples with walk 3 in the next region. Braces track the queries served by each walk.}
\Description{Two paths join at a common exit and acquire a third partner before continuing along a single path.}
\label{fig:flight}
\end{figure}

We therefore revisit the coupling decisions throughout the simulation. Whenever active walks from different clusters become compatible, we jointly sample their next states and merge those that agree. A merged walk remains eligible for subsequent coupling (Fig.~\ref{fig:flight}), allowing a single continuation to serve an increasing number of queries across multiple clusters. Different from planned connections, such connections are incompatible to CRN due to synchronization conflicts of merging. These connections arise dynamically and require no prior correlation estimates. Their effectiveness depends on how often compatible walks are simultaneously available, motivating the scheduling strategy described next.

\subsection{In-flight Coupling Scheduler}

\label{sec:scheduler}

Two walks may visit the same region at different stages of a simulation. The strong Markov property allows the scheduler to advance walks in batches and regroup them after each transition, provided that each draw preserves the conditional marginal law. Larger batches offer more partners but increase the cost of finding compatible groups.

\textit{Preserving effective sample size.} While positive correlation between different queries reduces the variance of their difference, positive correlation among repeated samples of the same query increases the variance of its sample mean. For $n$ samples with equal marginal variance and average pairwise correlation $\bar\rho$, the effective sample size is $n_{\mathrm{eff}}=n/(1+(n-1)\bar\rho)$. To avoid such degeneration, each active walk therefore carries a bit mask $M$ encoding the set of query indices it serves. A candidate walk with mask $M_i$ can join a coupling group with aggregate mask $M_{\mathcal G}$ only if $M_i\,\mathtt{AND}\,M_{\mathcal G}=0$. Upon admission, a bitwise OR updates the group mask, and each merged continuation inherits the union of its members' masks. Since each coupled transition advances at most one sample of any given query and preserves its conditional transition law using fresh randomness, repeated harmonic samples of the same query remain mutually independent, guaranteeing $n_{\mathrm{eff}}=n$ under fixed sample allocations.

\textit{Maintaining concurrency.} As walks terminate or merge, the number of available partners progressively decreases. Moreover, a merged walk accumulates query indices, further restricting its choice of compatible partners. Both effects become particularly pronounced toward the end of a sampling round. A rolling window of $L_{\rm live}$ unfinished sampling rounds maintains concurrency by admitting a new round whenever an existing one finishes. Each round launches a fixed amount of samples from every cluster with remaining sampling budget. All active walks share a common pool, enabling coupling across both clusters and sampling rounds subject to the disjointness constraint above.

\textit{Spatial queues.} Safe balls serve as meeting regions. Greedy placement rewards additional coverage near the ball centers, where exit laws overlap more strongly (Proposition~\ref{prop:compact-cluster}). During each wave, walks advance until they terminate or enter a meeting ball. The scheduler groups arrivals by ball and attempts to couple compatible walks within each queue. Once local regrouping ends, the remaining walks advance from the region.

For heavily populated queues, an inverted bit index records all queued walks associated with each query. A bitwise OR over the entries corresponding to a group's query indices identifies all conflicting walks simultaneously, excluding them before geometric neighbor searches.

\textit{Repeated coupling within a ball.} At high local concurrency, coupling directly on the boundary of a meeting ball would disperse all participating walks after a single attempt. Smaller coupling balls strictly contained in the meeting ball allow successive rounds of regrouping and merging without additional boundary distance queries.

Given a meeting ball $B(c,R)$, the scheduler processes queued walks from the rim inward, prioritizing those with less spatial clearance. Each unassigned walk at $x$ serves as an anchor and proposes three candidate centers, namely $x$, $c$, and the midpoint between $x$ and its nearest compatible neighbor admitting a common inner ball. Each candidate center $b$ induces a ball $B_b=B(b,r_b)$ with $r_b=(1-\delta)(R-\|b-c\|)$. Candidates with $r_b<\mu R$ are discarded.

Starting from the anchor, each candidate group grows by adding compatible walks in increasing order of distance to $b$. A full match among $s$ walks eliminates $s-1$ continuations with probability $m$. To efficiently select the group size, the planar Poisson kernel provides a lower bound on the expected saving from a full match,

\begin{equation}
g(\mathcal G)=(s-1)m \geq(s-1)\frac{1-q}{1+q}, \qquad q=\max_{i\in\mathcal G}\frac{\|x_i-b\|}{r_b}.
\label{eq:group-selection}
\end{equation}

This bound admits constant-time updates as the group grows. Only the highest-scoring prefix for each candidate center undergoes a refined evaluation of $m$. For two walks with normalized complex coordinates $a_1,a_2$, the common mass admits the closed form $m=\frac{2}{\pi}\arccos |(a_1-a_2)/(1-\bar a_1a_2)|$. For larger groups, a fixed angular quadrature estimates $m=\mathbb E_{y\sim p_1}[\min_i p_i(y)/p_1(y)]$ using twelve evenly spaced directions transformed by $F_{a_1}$. This approximation affects group selection only, preserving the exact marginal laws of the subsequent exit sampler.

The candidate group with the largest refined score proceeds to joint exit sampling if $(s-1)\widehat m\geq g_{\min}$. Strict containment ensures that both merged and unmatched walks remain inside the meeting ball and immediately become available for regrouping. This process repeats until no candidate satisfies the saving threshold.

\subsection{Covariance-Aware Sampling and Reconstruction}

\label{sec:reconstruction}

Coupling provides low-variance estimates of differences between queries, even when their individual estimates remain noisy. Consequently, improving the estimate at one query can benefit other queries through these differences. For instance, an accurate measurement of $u_i$ also improves the estimate of $u_j$ through $u_j=u_i-(u_i-u_j)$. This observation motivates a GD reconstruction~\cite{Kettunen2015,Wu2026} whose predicted uncertainty further guides sample allocation.

\textit{Reconstruction and allocation.} Each sampling task $t$, corresponding to an individual query, a local cluster, or a long edge, produces a vector of returns $\mathbf Y_t$ with covariance $\Sigma_t$. Let $P_t$ extract the corresponding entries from the global solution $\mathbf u$, such that $\mathbb E[\mathbf Y_t]=P_t\mathbf u$. For example, a long edge connecting $x_i$ and $x_j$ gives $P_t\mathbf u=(u_i,u_j)^\top$.

Each cluster observation can equivalently be expressed through its mean and a set of linearly independent pairwise differences. This change of basis preserves the covariance-weighted least-squares objective, so the original returns and their joint covariance suffice for GD reconstruction. In particular, inverse covariance weighting assigns greater importance to the low-variance differences produced by coupling.

Given $n_t$ samples with average return $\bar{\mathbf Y}_t$, their sample mean has covariance $\Sigma_t/n_t$ under independent sampling. Minimizing the residuals weighted by their corresponding precisions yields the generalized least-squares estimator. Its normal matrix $M$ accumulates the information contributed by all sampling tasks, and its inverse predicts the covariance of the reconstruction. This leads directly to an A-optimal allocation~\cite{SchadenUllmann2020,Croci2023} minimizing the total predicted variance under a computational budget $B$,

\begin{equation}
\begin{aligned}
\hat{\mathbf u} &=\arg\min_{\mathbf u} \sum_t n_t \|P_t\mathbf u-\bar{\mathbf Y}_t\|_{\Sigma_t^{-1}}^2,\\
M(\mathbf n) &=\sum_t n_t P_t^\top\Sigma_t^{-1}P_t,\\
\mathbf n^* &=\arg\min_{\mathbf n\geq0} \operatorname{tr}\big(M(\mathbf n)^{-1}\big) \quad\text{s.t.}\quad \sum_t c_t n_t\leq B,
\end{aligned}
\label{eq:joint-design}
\end{equation}

where $\|\mathbf x\|_W^2=\mathbf x^\top W\mathbf x$ and $c_t$ denotes the cost of one draw. The same covariance model thus determines both how frequently each task is sampled and how its observations contribute to the final reconstruction.

\textit{Pilot estimation.} A small pilot budget provides regularized estimates of the marginal variances and joint correlations. Estimating the cost of a coupled task requires additional care, since a cluster of $s$ queries may generate anywhere from one to $s$ distinct continuations. Repeated first-step draws estimate the expected number of distinct exits, accounting for both full and partial matches without simulating the remaining walks. A conservative upper bound on this expectation serves as the cluster cost $c_t$ in the pooled solver.

Individual queries and local clusters compete for the remaining budget. When planned connections are enabled, the allocator first fixes the local cluster quotas and subsequently distributes the remaining budget among individual queries and long edges. Additional dependencies and computational savings introduced by in-flight coupling make the predicted covariance and cost approximate.

\setcounter{dbltopnumber}{2}
\section{Experiments}
\label{sec:experiments}

\begin{figure*}[t]
\centering
\includegraphics[width=\linewidth]{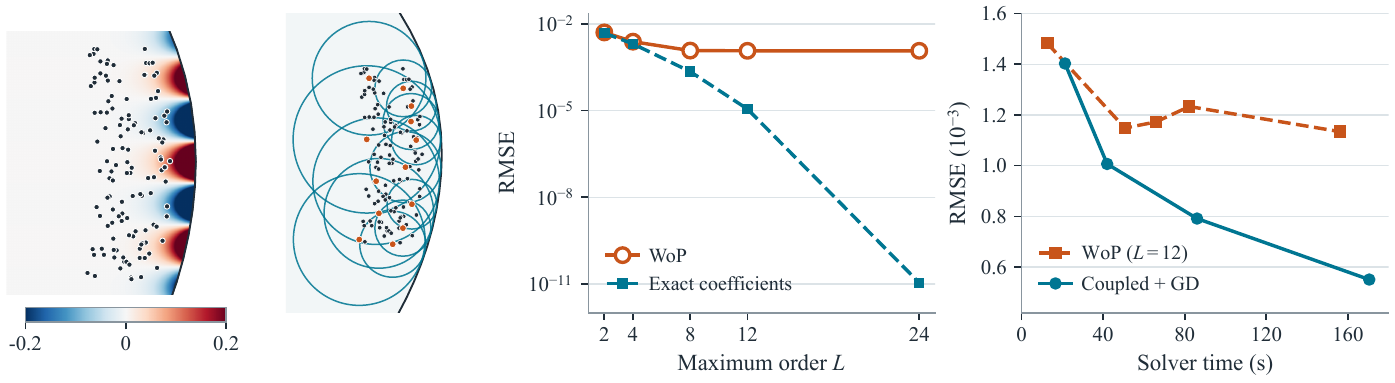}
\caption{Clover. From left to right, the exact field clipped at $\pm0.2$ with 128 queries, the 13 first-step disks with centers in orange, the effect of harmonic order at 179 million geometry calls, and convergence with solver time. The exact-coefficient curve isolates truncation on the same six probe layouts.}
\Description{Nested circles cover queries beside an oscillating boundary. The measured error levels off as the order increases, while the exact-coefficient error continues to fall.}
\label{fig:clover}
\end{figure*}
\begin{figure*}[t]
\centering
\includegraphics[width=\linewidth]{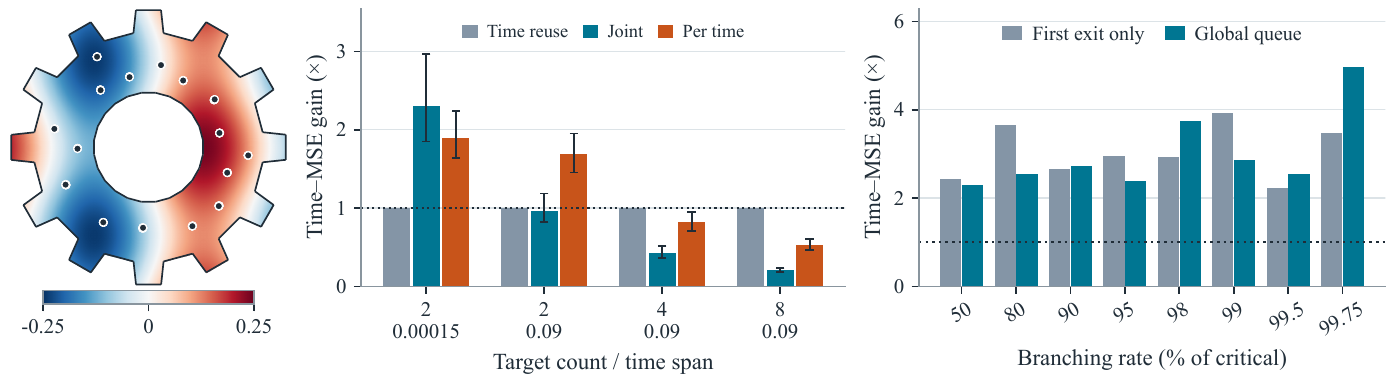}
\caption{Gear. Left, the exact heat solution at the earliest target time $t\approx0.075557$ with 64 locations in 16 clusters. Center, 128 locations with target count above time span. Bars show gain over time reuse with paired 95\% bootstrap intervals. Right, efficiency relative to independent branching trees. The dotted line marks parity.}
\Description{A heat field on a gear, a comparison of joint and per-time coupling, and paired bars comparing first-step coupling and a global queue at eight branching rates.}
\label{fig:gear}
\end{figure*}

We report pooled RMSE and efficiency gain $\overline{T\,\mathrm{MSE}}_{\rm base}/\overline{T\,\mathrm{MSE}}_{\rm ours}$, averaging per-run products over six seeds unless specified. Clover and heat solver times include pilot walks and exclude offline setup and GD reconstruction. Branching and resetting use CPU time.

\subsection{When does harmonic order matter?}
\label{sec:clover-test}
On Clover the exact field is $e^{160(x-0.943818)}\cos(160(y-0.256058))$. To isolate truncation in Walk on Probes (WoP)~\cite{Huang2026}, we replace sampled coefficients with analytic ones while preserving the probes and blending weights (Fig.~\ref{fig:clover}). At orders 2, 4, 8 and 12 the resulting RMSE falls from $4.82$ to $2.04$, $0.223$ and $0.0113$ in units of $10^{-3}$. Increasing the order from 12 to 24 barely changes measured WoP error. Truncation explains much of the low-order error but little at order 12.

At 32 million target calls, order-12 WoP leads with RMSE $1.48\times10^{-3}$ in 12.66~s versus $1.69\times10^{-3}$ in 12.35~s for coupling (5\% pilot target, five live rounds). Coupling gains $2.31\times$ and $3.90\times$ at 256 and 512 million calls. At 512 million calls, coupling takes 9\% longer but halves RMSE. The high-budget gain comes from accuracy even with full probe coverage.

\subsection{Sharing continuations across processes}
\textit{Heat diffusion.} On Gear, $u=0.6e^{-16t}\sin(4x)+0.4e^{-25t}\cos(5y)$. Time reuse~\cite{Zhou2026} serves all targets with one walk per location. Joint coupling groups locations and times in one first step. Per-time coupling groups locations separately at each target. Fig.~\ref{fig:gear} fixes 16 clusters of eight locations within $0.022$ local radii, with 512 samples per query, tolerance $10^{-5}$ and 12 seeds.

For two nearby times, walks can reach a common cap and share a continuation across both space and time. Joint coupling gains $2.31\times$ over time reuse ($1.95\times$ at 64 locations). Widening the gap from $0.00015$ to $0.09$ makes cap survival less likely, reducing the gain to $0.97\times$. Per-time coupling still gains $1.69\times$, but pays for each time slice. Time reuse wins at four and eight targets. Its cost grows from just $0.23$ to $0.25$~s as the target count quadruples.

\textit{Multiplicative branching.} For $\Delta u+\beta(u^2-u)=0$ with boundary value $0.9$, each tree returns $0.9^N$ for $N$ leaves. At each of eight rates, all 16 clusters take their first coupled step before their descendants enter one global queue. Each wave pairs nearby particles in the same meeting disk only if their 64-bit root masks are disjoint, preserving independence between siblings. Unmatched particles advance individually. With 4,000 to 280 trees per query and a $384^2$ reference, the queue gains $2.30$--$4.98\times$ over independent trees and improves on first-step coupling at four rates. At $99.75\%$ of the estimated critical rate $47.87$, sharing later subtrees raises the gain from $3.48\times$ to $4.98\times$.

\begin{figure*}[t]
\centering
\includegraphics[width=\linewidth]{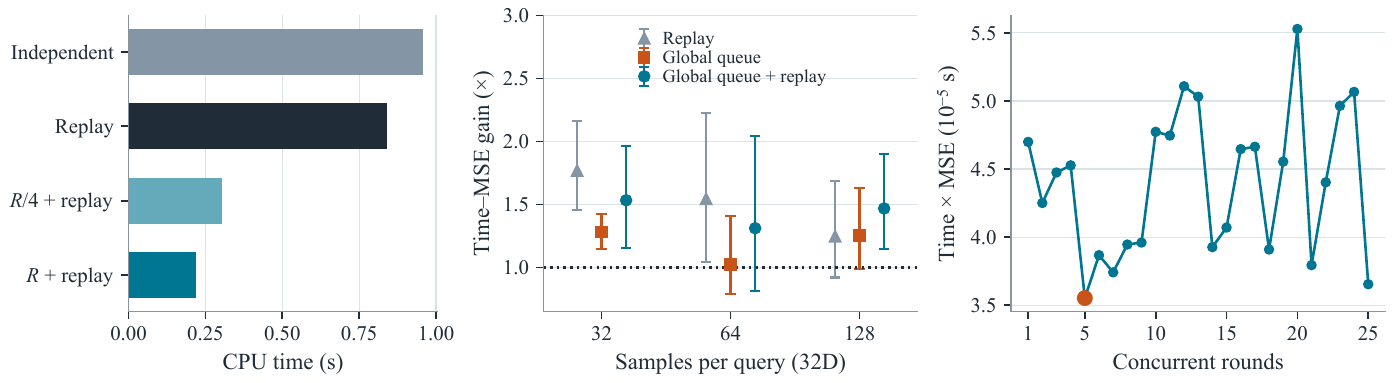}
\caption{Left, Gear CPU time at 8,192 samples per location. $R/4$ and $R$ label the first-exit disk radii used before reset replay. Center, 32D reset policies at $\lambda=4096$ relative to independent walks (paired 95\% bootstrap intervals). Right, Clover at fixed sample quotas. Orange marks the lowest observed time--MSE product.}
\Description{Full-radius replay has the lowest CPU time. The global queue with replay gains 1.47 times at 128 samples per query. The observed cost reaches its minimum at five concurrent rounds.}
\label{fig:reset}
\end{figure*}
\begin{figure*}[t]
\centering
\includegraphics[width=\linewidth]{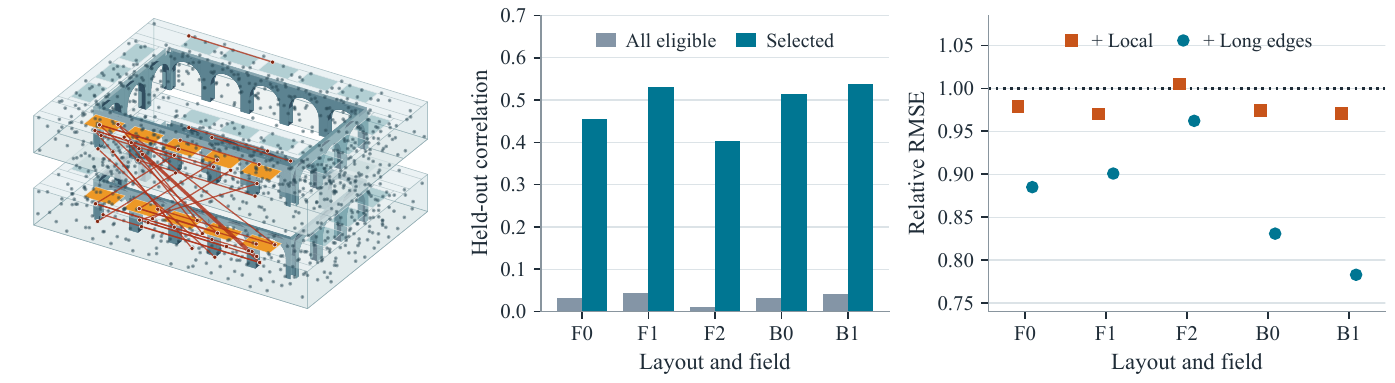}
\caption{Arcade. Left, the two floors separated for visibility, with heated panels in gold and the 34 most correlated eligible Bays-1 pairs in red. Center, mean correlation on held-out pilot samples. Right, GD reconstruction with local clusters and with long edges added, relative to point sampling (dotted line). F and B denote Free and Bays. Digits index boundary fields.}
\Description{Long edges connect distant bays. Selected pairs have higher held-out correlation and reduce reconstruction error in all five cases.}
\label{fig:arcade}
\end{figure*}

\textit{Resetting.} On Gear, a rate-12 clock resets walks uniformly to the annulus $[0.5,0.7]$ with probability $0.75$ and to a disk of radius $1.25$ otherwise. Exterior landings terminate the walk. Replay shares one reset landing and its continuation per round. Only $22.7\%$ of walks reset before leaving Gear, limiting replay to a $1.09\times$ gain across 12 seeds.

Can a shorter first step merge more walks before the clock rings? Each cluster uses a first-exit disk centered at its centroid $c$ with radius $R=0.995\,\mathrm{dist}(c,\partial\Omega)$, leaving a small safety margin. All starts lie within $0.024R$ of $c$, so shrinking the disk to $R/4$ retains every start while reducing the diffusion time scale sixteenfold. At either disk exit, the strong Markov property and the memoryless clock allow the process to restart. The smaller disk eliminates slightly more continuations at the first exit ($70.3\%$ vs.\ $68.2\%$), but the larger disk cuts geometry calls from 2.68 to 2.28 million and raises the gain with replay from $3.55\times$ to $4.29\times$ (Fig.~\ref{fig:reset}).

On a 32D nonconvex mesh, 160 uniform queries reset to one of two mirrored distributions with probabilities $0.5\pm0.225x_1$. The global queue pools all walks each round. A shared uniform tests each walk's reset probability and a second selects its component. After a miss, a walk exits its ball and takes up to 24 additional local steps while the reset probability bound $\lambda r^2/(2d)$ stays below $0.02$. Each local step tests its own clock. The first request per component samples a landing and continuation for replay throughout the round. At $\lambda=4096$ and 128 samples per query, the global queue with replay gains $1.47\times$ versus $1.25\times$ for either alone (Fig.~\ref{fig:reset}). Replay leads at smaller budgets. A separate 128-sample sweep gives combined gains of $1.00$, $1.16$, $1.14$ and $1.27\times$ at rates 32, 128, 384 and 4096 as reset incidence rises from $2.9\%$ to $58.7\%$.

\subsection{When does in-flight coupling pay off?}
\label{sec:scheduler-test}
\begin{table}[t]
\caption{Gear heat solve times (s) for two live rounds and 2,048 samples per query over 18 held-out seeds. Each original edge is split uniformly to vary BVH cost at fixed geometry.}
\label{tab:queue}
\centering\small
\begin{tabular}{@{}lrrr@{}}
\toprule
Boundary segments & 72 & 4,608 & 73,728 \\
\midrule
First step only & 0.273 & 0.528 & 1.229 \\
In flight & 0.357 & 0.544 & 1.054 \\
\bottomrule
\end{tabular}
\end{table}
In-flight coupling saves 25\% of BVH calls at every resolution (Table~\ref{tab:queue}). On the original Gear these savings fall short of scheduling costs. On the finest subdivision in-flight coupling speeds up the solve by $1.17\times$ (paired 95\% bootstrap interval $1.15$--$1.18$). The time--MSE gain is less certain at $1.05\times$ ($0.84$--$1.30$). The same saved walks pay for scheduling only when BVH queries are expensive.

On Clover, one, five and 25 concurrent rounds eliminate 288k, 386k and 467k walks after the first step in 12.44, 12.35 and 13.59~s. Five rounds minimize measured time--MSE across 25 windows at fixed quotas, with two timings per seed (Fig.~\ref{fig:reset}).

\subsection{Long edges across the Arcade}
Only 26.7\% of the 1,105 Free queries and 27.6\% of the 1,105 Bays queries belong to admissible local groups. Repeated architectural features nevertheless give distant queries similar responses to shared directions (Fig.~\ref{fig:arcade}). Screening 1,024 pilot draws for correlation above 0.5 and separation of at least eight scene units retains 2,012--5,506 pairs per case. In a separate split check on retained columns, pairs selected on 512 rows achieve mean correlation 0.403--0.538 on the remaining 512, compared with 0.012--0.043 for all eligible pairs.

Across 24 repetitions per case, adding these differences to the local GD design reduces RMSE by 4.3--19.3\% against a reference of $2^{28}$ samples per query. Each arm spends 816.5--820.0 million production geometry calls. These matched budgets exclude discovery and the 512-sample covariance and cost pilots, which alone add 11.6--27.4\% for the long-edge arm. Long edges thus supply useful differences even where local clusters are sparse.
\section{Conclusion}
\label{sec:conclusion}
Matching exits saves work by sharing continuations. Even when walks stay distinct, correlated returns sharpen the differences used in reconstruction. On the Arcade, pilot samples reveal useful pairs beyond the reach of local disks. On Gear, shorter steps merge more walks yet cost more overall. These results suggest selecting groups by both their meeting probability and the cost of the continuation they could share.

\bibliographystyle{ACM-Reference-Format}
\bibliography{sample-base}
\appendix
\section{Proofs}
\begin{proof}[Proof of Proposition~\ref{prop:variance-reappearance}]
Consider the unit ball with boundary data $g(z)=z_1$. Fix $x_1=0$ and $x_3\neq0$, and let $x_2\to x_1$. Denote the difference variance of the first two queries in a cluster of size $s$ by $V_{12}^{(s)}$. For pairwise maximal coupling, the common mass converges to one, implying $V_{12}^{(2)}\to0$.

For the three-way coupling, the failure probability converges to $\delta=\int_{\partial B}(p_1-p_3)_+\,dS>0$. With probability $1/3$, the first query is selected as the reference. Upon rejection, it retains its proposal while the second query draws from the residual sampler independently of that proposal. Both conditional exit densities converge to $r=(p_1-p_3)_+/\delta$. By the law of total variance, $\liminf_{x_2\to x_1}V_{12}^{(3)} \geq (2\delta/3)\operatorname{Var}_{r}(g)>0$. The ratio $V_{12}^{(3)}/V_{12}^{(2)}$ can therefore be arbitrarily large.

\end{proof}

\begin{proof}[Proof of Proposition~\ref{prop:compact-cluster}]
We have $p_k(z)/p_i(z)\leq C_\rho$ for all $i,k\in\mathcal C$ and $z\in\partial B$, where $C_\rho=((1+\rho)/(1-\rho))^d$. Consequently, $h(z)\geq p_i(z)/C_\rho$ and $p_k(z)-h(z)\leq(C_\rho-1)p_i(z)$. Since $p_k-h$ is the exit subdensity associated with coupling failure, the Markov property yields $\mathbb E[(Y_k-a)^2\mathbf 1_F] \leq(C_\rho-1)\mathbb E[(Y_i-a)^2]$ for any constant $a$. Taking $a=\mathbb E[Y_i]$ and applying $(Y_i-Y_j)^2\leq2(Y_i-a)^2+2(Y_j-a)^2$ on $F$ gives the desired bound by symmetry.
\end{proof}

\end{document}